\pdfoutput=1
\documentclass[11pt]{article}
\usepackage[T1]{fontenc}
\usepackage{libertine}
\usepackage[margin=1in]{geometry}
\usepackage{amsmath}
\usepackage{amsthm}
\usepackage{mathtools}
\usepackage[libertine]{newtxmath}
\usepackage[scaled=0.96]{zi4}
\usepackage{upquote}
\usepackage{mathrsfs}
\usepackage{microtype}
\usepackage[shortlabels]{enumitem}
\usepackage{booktabs}
\usepackage{float}
\usepackage{graphicx}
\usepackage{xcolor}
\usepackage{tcolorbox}
\usepackage{leanquote}
\newcommand{\leanrev}{fb93d92ed7c36de903c3992974858e195f8383fc}
\leanquotesetup{
  project=lean/,
  file=Abstract.lean,
  sourceurl=https://github.com/edemaine/prismatoid-unfolding/blob/\leanrev/lean/,
  logo=lean,
  breakable=false,
  proof=false,
  morekeywords=[2]{Plane,Space,Prismatoid,Facet,EdgeUnfolding,SetLike,Path,Sym2,unitInterval}
}
\usepackage{xurl}
\usepackage[hidelinks]{hyperref}
\hypersetup{
  pdftitle={Edge Unfolding and Continuous Blooming of Convex Prismatoids},
  pdfauthor={Erik D. Demaine and Joseph O'Rourke}
}

\definecolor{figblue}{RGB}{41,110,166}

\setlist{itemsep=3pt,topsep=5pt}
\let\realbfseries=\bfseries
\def\bfseries{\realbfseries\boldmath}

\newcommand{\hide}[1]{}

\newcommand{\figlab}[1]{\label{fig:#1}}
\newcommand{\seclab}[1]{\label{sec:#1}}

\newcommand{\secref}[1]{\ref{sec:#1}}
\newcommand{\figref}[1]{\ref{fig:#1}}

\def\b{{\beta}}

\def\g{{\gamma}}
\def\d{{\delta}}
\def\e{{\varepsilon}}

\def\R{{\mathbb{R}}}

\def\int{{\operatorname{int}}}

\def\defn#1{\textit{\textbf{\boldmath #1}}}

\title{%
Edge Unfolding and Continuous Blooming of Convex Prismatoids
}

\author{
Erik D. Demaine\thanks{
Massachusetts Institute of Technology, \texttt{edemaine@mit.edu}}
\and
Joseph O'Rourke\thanks{
Smith College, \texttt{jorourke@smith.edu}}
}

\date{}

\begin{document}
\maketitle

\begin{abstract}
We prove that every convex prismatoid
(the convex hull of two possibly degenerate convex polygons in parallel planes)
has an edge unfolding: we can cut along edges and unfold the prismatoid to a
nonoverlapping planar polygon (net).
Moreover, the unfolding can be ``bloomed'':
opened continuously from the 3D polyhedron to the 2D net
while avoiding collisions between the rigid faces.
The blooming is monotone, opening one hinge at a time,
and uses the same cut tree and hinge-opening schedule for all heights
of the prismatoid, both computable in linear time.
When both polygons are nondegenerate, it forms a petal unfolding
relative to either polygon as base, with a caterpillar cut tree.
\end{abstract}

\begin{tcolorbox}[colback=figblue!6!white,colframe=figblue!65!black,boxrule=0.6pt,arc=2pt,left=10pt,right=10pt,top=8pt,bottom=8pt]
This paper (\href{https://github.com/edemaine/prismatoid-unfolding/blob/main/paper.tex}{\texttt{paper.tex}}) is the \emph{human half} of a \defn{hybrid human/AI paper}:
it gives a human-readable overview of the results, proof ideas, and formal theorem statements.
The proof is verified in Lean~4. See Section~\secref{AI} for details of our approach, and
\href{https://github.com/edemaine/prismatoid-unfolding}{the repository}~\cite{ErikPrismatoidRepo}
for the \href{https://github.com/edemaine/prismatoid-unfolding/tree/main/lean}{complete Lean code},
\href{https://edemaine.github.io/prismatoid-unfolding/}{interactive visualizer}, and the
\href{https://edemaine.github.io/prismatoid-unfolding/slop.pdf}{companion AI half (\texttt{slop.pdf})}.
\end{tcolorbox}

\section{Introduction}
\seclab{Intro}

In 1525, D{\"u}rer~\cite{durer} introduced the idea of
\defn{edge unfolding} of a convex polyhedron:
cutting the surface along some of its edges
and then flattening the remaining surface to a single, nonoverlapping
planar piece called a \defn{net}.%
\footnote{``Overlap'' can be defined in two ways, depending on whether
  we also forbid unintended boundary contacts of the net,
  or only forbid shared interior points of the net.
  For the purposes of this paper, both definitions behave the same.}
In 1975, Shephard~\cite{shephard} posed the question of
whether every convex polyhedron has a net,
a problem now often called ``D{\"u}rer's problem''.
While nonconvex polyhedra with triangular faces
can fail to edge-unfold~\cite{bdekms-upcf-03},
the convex case remained open for half a century.
In 2026, Barish~\cite{BarishDurerRepo} showed that the answer is ``no'':
there are triangulated convex polyhedra where every attempt to edge-unfold overlaps.
See~\cite{ErikDurerRepo,ShiotaKamataDurerRepo} for additional examples
of such ``ununfoldable'' convex polyhedra.

Nonetheless we can ask \emph{which} convex polyhedra admit edge unfoldings.
Positive results have remained remarkably sparse~\cite[Section~22.5]{do07}.
Beyond trivial classes such as prisms and pyramids,
known edge-unfoldable convex polyhedra include the following:
\begin{enumerate}
\item Polyhedra with at most $6$ vertices~\cite{DiBiase90,LangermanEdgeUnfoldings}.
\item \defn{Domes}, where a distinguished base face shares an edge
  with every other face~\cite[Section~22.5.2]{do07}.
\item Every convex polyhedron after a suitable affine stretching
  (yielding sufficiently thin polyhedra)~\cite{ghomi14}.
\item Sufficiently flat, acutely triangulated \defn{convex caps} (terrains)
  closed by a flat base~\cite{o-eunfcc-18,o-eunfcc-add-17}.
\item \defn{Prismoids}, which are the
  convex hulls of two equiangular convex polygons in parallel planes
  with parallel corresponding edges,
  so all lateral faces are trapezoids~\cite{o-upwo-01}.
\end{enumerate}

A natural extension of prismoids is to remove the parallel/equiangular
conditions.
In other words,
a \defn{prismatoid} is the convex hull of two convex polygons $B$ and $A$ in parallel planes,
with no restrictions on the shapes of $B$ and $A$.
Figure~\figref{Example1_3D} shows an example.
Prismatoids form a considerably wider class of polyhedra, and despite
significant effort, it remained open whether
every prismatoid has an edge unfolding.
Arguably, this was the simplest unsolved class of polyhedra
with respect to edge unfolding.

\begin{figure}[htbp]
\centering
\includegraphics[width=0.6\textwidth]{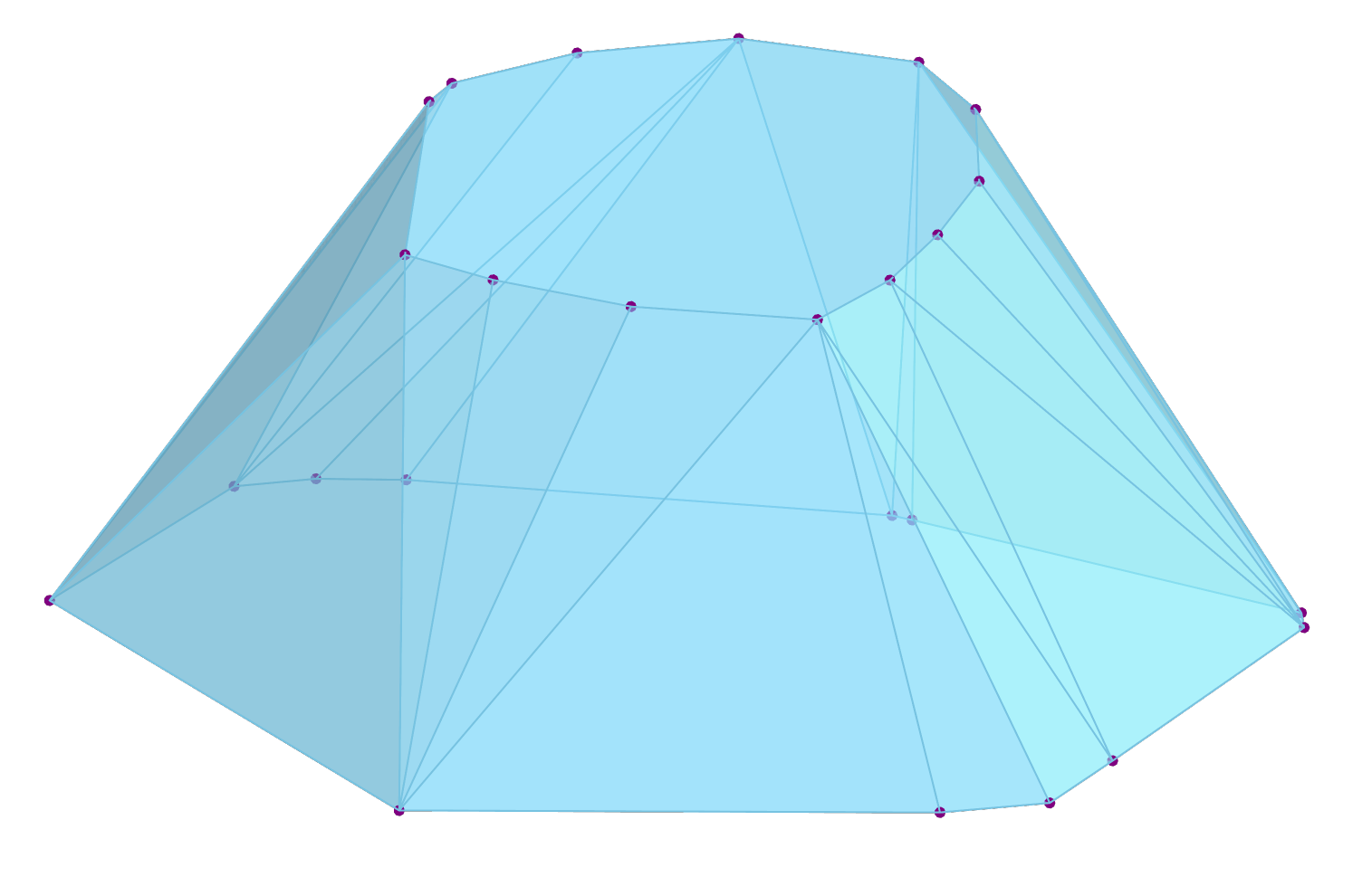}
\caption{A prismatoid, unfolded in Figure~\figref{h2000_labels}.}
\figlab{Example1_3D}
\end{figure}

Past effort on prismatoids included several papers and two Ph.D. theses,
spanning more than twenty years~\cite{a-rps-05,orourke-band,band,o-ufncp-13,bdm,radons,radons2022discrete}.
In particular, this work established edge unfoldings for
triangulated lid-less prismatoids~\cite{o-ufncp-13}
(described in more detail below),
sufficiently tall prismatoids and rectangular-base prismatoids with nonobtuse
remaining faces~\cite{bdm},
and nested prismatoids (where the lid projects inside the base or vice
versa)~\cite{radons,radons2022discrete}.

In this paper, we report on an AI-assisted proof (formally verified in Lean~4)
that in a sense completes this earlier work, showing
that indeed every prismatoid has an edge unfolding.
Moreover, the unfolding can be continuously ``bloomed''~\cite{mp08,bloom}
by monotonically opening the hinge angles while
avoiding self-crossing, as explained in Section~\secref{Blooming}.
Both the cut tree and blooming schedule can be computed in linear time.
We also provide an
\href{https://edemaine.github.io/prismatoid-unfolding/}{interactive web visualizer}~\cite{ErikPrismatoidRepo}
implementing the unfolding algorithm and animating the blooming.

\section{Notation}
The bottom and top convex polygons of a prismatoid
are $B$ below and $A$ above, separated by height $h$.
Vertices of $B$ are $b_i$; vertices of $A$ are $a_j$.
\defn{Lateral} faces (not $B$ or $A$) are either triangles or trapezoids.
Each \defn{$B$-triangle} $B_i$ shares an edge with $B$;
each \defn{$A$-triangle} $A_j$ shares an edge with $A$.
Lateral edges $b_i a_j$ are called \defn{ribs}.
See Figure~\figref{h2000_labels}.
To edge-unfold, edges are either cut or remain hinges.
The cut edges form a spanning tree of the vertices~\cite[Lemma~4]{bdekms-upcf-03}
(see also~\cite[Section~22.1.3]{do07}).

\begin{figure}[htbp]
\centering
\includegraphics[width=0.75\textwidth]{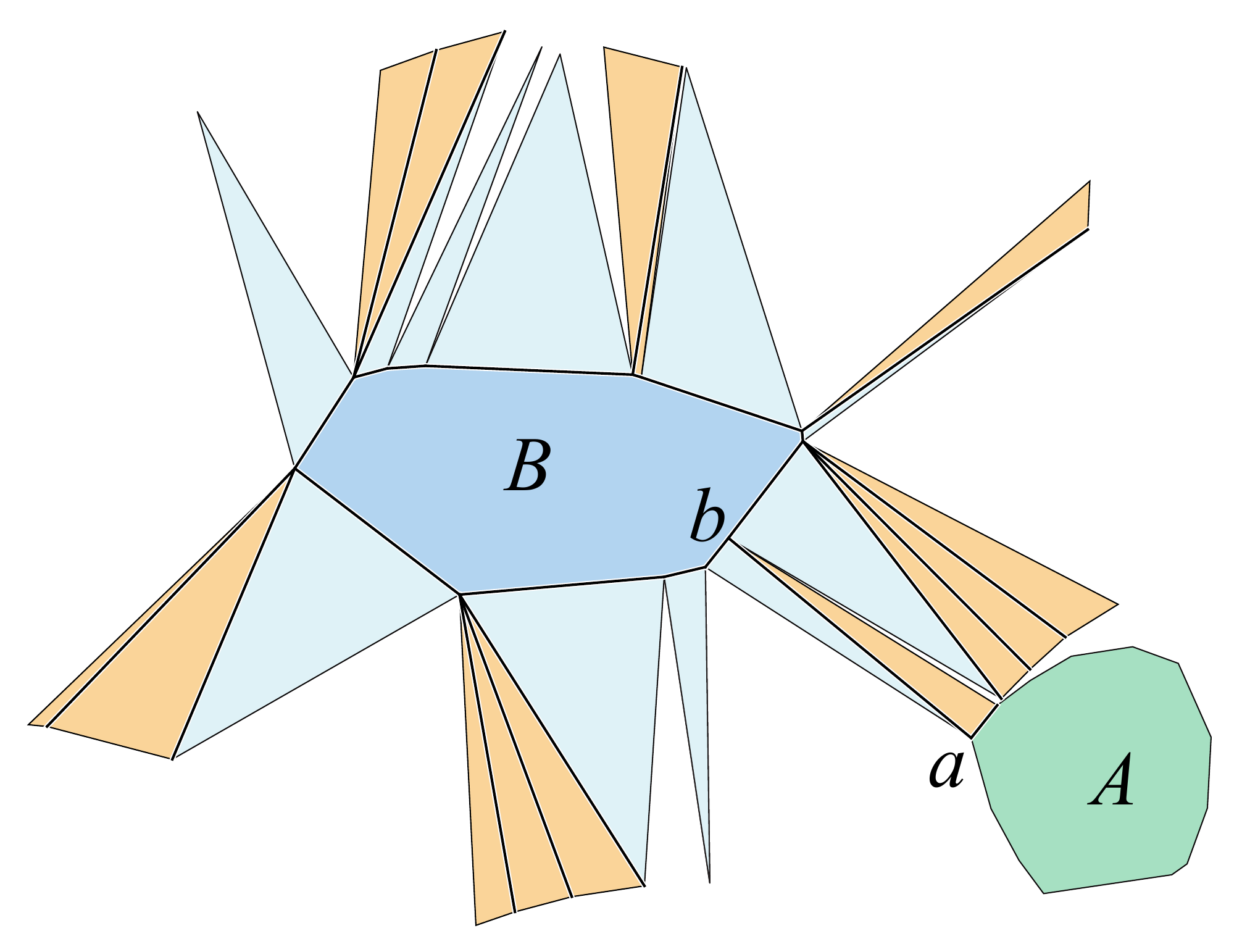}
\caption{Prismatoid from Figure~\figref{Example1_3D} unfolded into
the plane of $B$.
$B_i$ triangles (light blue) share an edge with~$B$.
$A$-fan triangles (orange) share an edge with~$A$.}
\figlab{h2000_labels}
\end{figure}

A \defn{petal unfolding} of a prismatoid retains all base $B$ edges
as hinges, and cuts all but one $A$ edge, the \defn{bridge}.
The $A$-triangles incident to one $B$-vertex $b_i$ form
an \defn{$A$-fan}.
If a fan is non-empty, its $A$-triangles need to be split by a cut rib
with one portion rotating counterclockwise (ccw) about $b_i$ and
the remaining portion rotating clockwise (cw).
(Just by happenstance, in Figure~\figref{h2000_labels}, all fans
turn as a unit without being split into ccw/cw portions.)

\section{Old \& New Algorithms}
\seclab{Algorithms}
\paragraph{Old algorithm.}
Three results on petal unfoldings from~\cite{o-ufncp-13} are:
\begin{enumerate}[(a)]
\item For a given height $h$, not every $A$-fan splitting avoids overlap.
\item But there is a splitting that avoids overlap except possibly with $A$.
\item The cut tree implied by the fan-splitting can be chosen
so that (b) holds for all $h>0$.
\end{enumerate}
Together (b) and (c) provide an algorithm to edge-unfold lid-less (or ``top-less'') prismatoids.

\paragraph{New algorithm and proof sketch.}
To follow the lid-less algorithm but to go beyond, our new algorithm needs to achieve
three goals:
\begin{enumerate}
\item Choose a ``safe'' bridge edge that connects $A$ to an $A$-triangle.
\item Choose to split each $A$-fan to avoid overlap with $A$ and with any other faces of the unfolded prismatoid.
\item Prove that these choices work for all $h>0$ so that the same cut tree suffices
independent of $h$.
\end{enumerate}

\begin{figure}[htbp]
\centering
\includegraphics[width=0.60\textwidth]{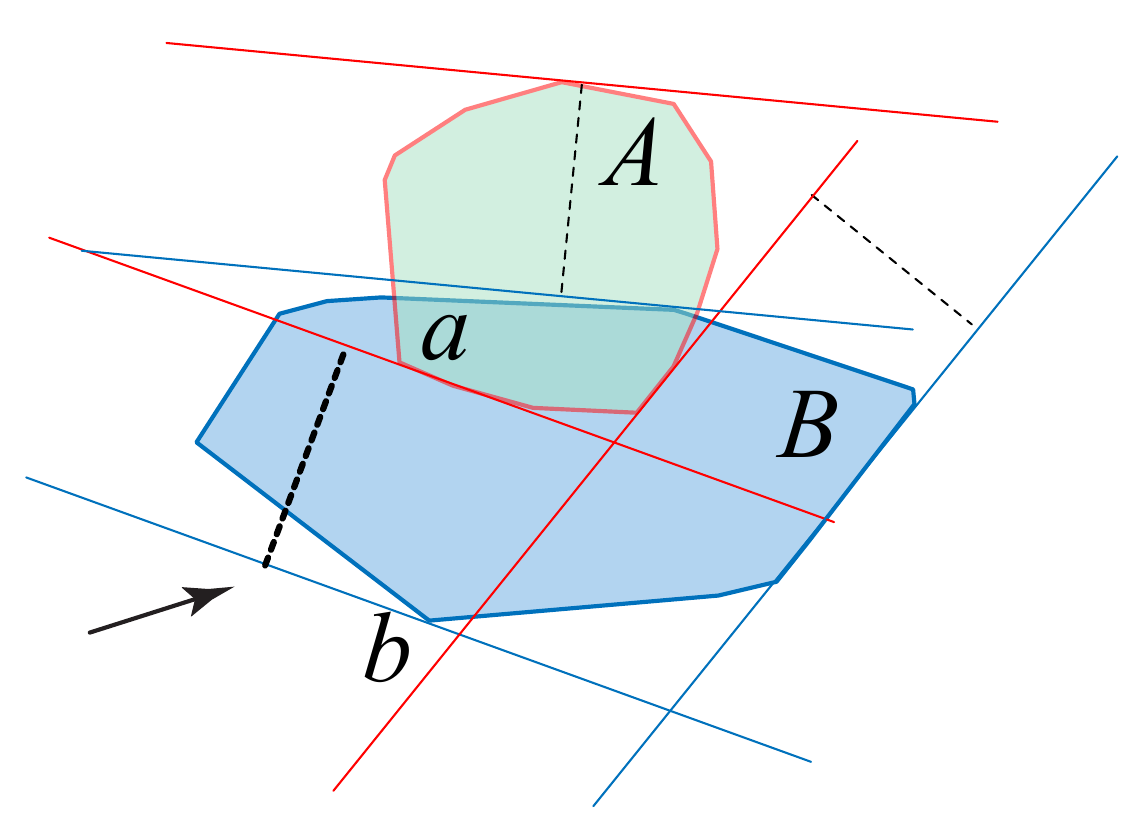}
\caption{Rotating calipers in three supporting positions. Maximum separation indicated.}
\figlab{RotCalipers}
\end{figure}

Step~1 --- the choice of a bridge $A$-triangle --- is accomplished by \defn{rotating calipers}, a standard computational geometry tool, e.g., \cite{ht-cws-88}.
As illustrated in Figure~\figref{RotCalipers}, the choice is determined by
the ``maximum support gap'', identified by parallel rotating calipers, one
supporting $B$ and the other supporting $A$,
when $A$ is projected to the $B$-plane.
There are details we skip here when adjacent $B$- and $A$-triangles are coplanar forming a trapezoid.

Step~2 considers the exterior angle $\beta_i$ at $b_i$ and splits the fan
at a rib that is in some sense in the middle of $\beta_i$.
We refer to \href{https://github.com/edemaine/prismatoid-unfolding}{the repository}~\cite{ErikPrismatoidRepo} for the technical details.

Step~3 --- proving these choices work for all $h>0$ --- requires using
``bent'' arcs separating all $B$-triangles,
 and carefully chosen tilted support lines to separate $A$ from all
 other faces.
 The need for care here is because there appears to be no natural
 partitioning of the unfolding, so ad hoc separating arcs seem necessary.
See Figure~\figref{h1_1000_5000} for multiple heights $h$.

Given the vertices of $B$ and $A$ in cyclic order,
the entire algorithm --- merging the edge normals of $B$ and $A$,
selecting the bridge in Step~1, splitting each $A$-fan in Step~2,
and ordering the blooming hinges in Section~\secref{Blooming} ---
runs in $O(|B|+|A|)$ linear time using only rational arithmetic on the coordinates
(analyzed in the \href{https://edemaine.github.io/prismatoid-unfolding/slop.pdf}{companion AI half, \texttt{slop.pdf}};
our Lean~4 formalization verifies existence and correctness rather than running time).

\begin{figure}[htbp]
\centering
\includegraphics[width=1.0\textwidth]{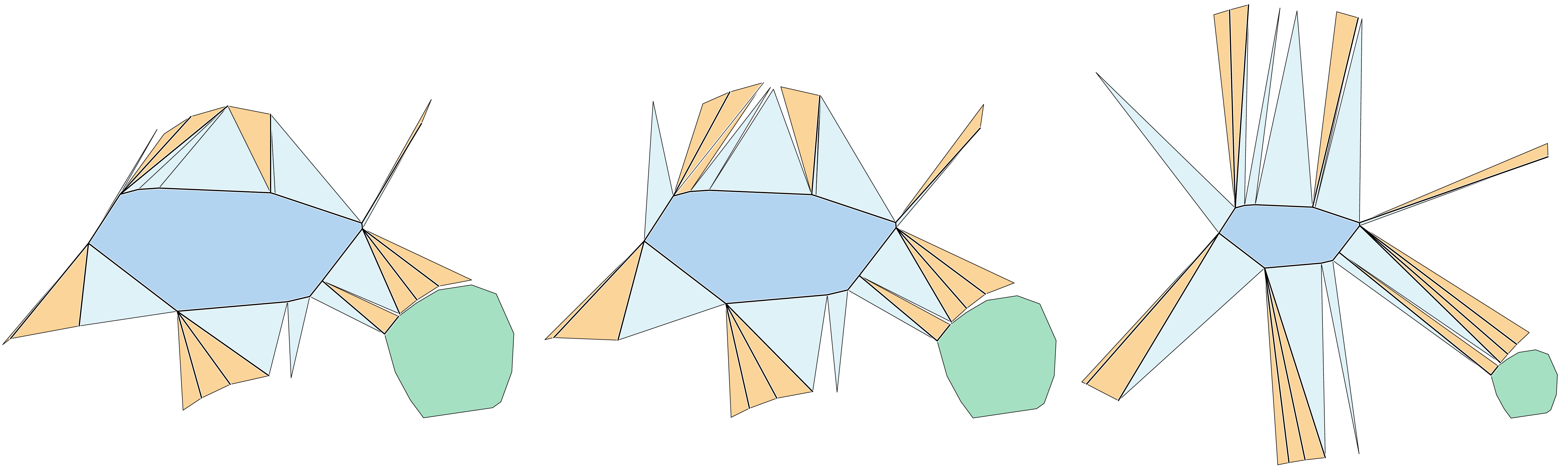}
\caption{$h = \e, 1, 5$ respectively, $\e \approx 0$.}
\figlab{h1_1000_5000}
\end{figure}


\section{Blooming}
\seclab{Blooming}
An edge unfolding of a convex polyhedron has a
\defn{continuous blooming} if, treating its faces as rigid plates
and its uncut edges as hinges,
there is a continuous
motion from the original 3D polyhedron
to a flat 2D net,
while avoiding intersection between the faces throughout the motion.
As reported in~\cite{mp08},
Robert Connelly conjectured that every convex polyhedron
can be continuously bloomed, and moreover with dihedral angles opening monotonically.
We now know that this cannot hold for convex polyhedra
that have no net, but it remains interesting to identify polyhedra
that can be bloomed, for those polyhedra can be manufactured
by reversing the blooming to fold their nets to 3D.

One of the few advances in this area
established two algorithms for blooming any convex polyhedron,
but allowing general cut edges, not necessarily following polyhedron edges~\cite{bloom}.
The only edge-unfolding blooming of which we are aware
applies only to
a somewhat artificial class of polyhedra~\cite{SkCL-CCCG,ov-sklcp-2024}.
Thus prismatoids are the first natural class of polyhedra
known to have a blooming via edge unfoldings.

Here we prove that every prismatoid has a continuous, monotone blooming.
The edge-unfolding cut tree is identical to the one leading to a net, and the result holds for
all $h>0$.
The algorithm employs ideas in~\cite{bloom}.
We sketch it below.

Let $B_*$, the \defn{root} triangle, be the $B$-triangle that supports the bridge to $A$.
\medskip
\begin{enumerate}
\item Choose any $B$-triangle $B_i$ that is not the root $B_*$.
$B_i$ may support an $A$-fan to either or both sides.
\item Let $\Pi_i$ be the plane containing $B_i$.
Flatten $B_i$'s $A$-fans one rib-hinge at a time,
starting from the outer $A$-triangle and working toward $B_i$.
The result is that $B_i$ and its $A$-fans now lie in $\Pi_i$.
Call this collection the \defn{petal} $p_i$.
\item Now rotate petal $p_i$ around $B_i$'s base edge down to the plane of $B$.
\item The root $B_*$ is handled a bit differently in several ways.
One is that the root petal $p_*$
is rotated to the plane of $B$ while $A$ remains rigidly attached at the
bridge edge. Then lastly $A$ is rotated about that bridge edge to the plane of $B$.
\end{enumerate}

One geometric difficulty is that in Step~2, portions of the $A$-fan for a petal
may temporarily dip below $z=0$, the plane of $B$, while flattening to $\Pi_i$.
The proof shows this can be handled by the same separating ``bent'' arcs used
in the net argument.

\section{Formal Verification in Lean}
\seclab{Lean}

Instead of describing a traditional proof in prose here,
we give a computer-checkable proof.
Specifically, the \href{https://github.com/edemaine/prismatoid-unfolding/tree/main/lean}{\texttt{lean/}} directory of our repository~\cite{ErikPrismatoidRepo}
contains a formalization of the results using the Lean~4 proof assistant.
Lean checks that all proofs are correct: the Python script
\href{https://github.com/edemaine/prismatoid-unfolding/blob/main/lean/check_prismatoid_lean.py}{\texttt{check\_prismatoid\_lean.py}}
runs Lean's \texttt{\#print axioms} check on every theorem (with warnings as errors)
to confirm that no \texttt{sorry} or nonstandard axioms are used beyond Lean's three standard
axioms (\texttt{propext}, \texttt{Classical.choice}, and \texttt{Quot.sound}).
The script can also recheck the proof with six Lean kernel checkers
(\texttt{leanchecker}, \texttt{leanchecker-paranoid}, \texttt{lean4lean},
\texttt{nanoda\_bin}, \texttt{con-leche}, and \texttt{con-ron}).

To trust the results, however, we need to establish that the Lean formalization
correctly represents the mathematical claims made in this paper.
To ease this verification, we provide a single Lean file,
\href{https://github.com/edemaine/prismatoid-unfolding/blob/main/lean/Abstract.lean}{\texttt{Abstract.lean}},
that contains all needed definitions and theorem statements
(beyond standard Mathlib definitions).
In the remainder of this section, we walk through the definitions and theorem
statements quoted directly from that file,
so the reader can verify our formal statements.
Aside from
\href{https://github.com/edemaine/prismatoid-unfolding/blob/main/lean/AbstractBridge.lean}{\texttt{AbstractBridge}},
which connects these concise statements to the full Lean proof by supplying the
omitted proofs below,
\href{https://github.com/edemaine/prismatoid-unfolding/blob/main/lean/Abstract.lean}{\texttt{Abstract.lean}}
imports only standard Mathlib modules
covering convexity, Euclidean space, affine dimension, simple graphs, unordered
pairs, and topology:

\leanquote[imports]{}

\subsection{Prismatoids and Polyhedra}

The 2D plane and 3D space each carry the usual Euclidean metric.
Here \texttt{Fin n} indexes coordinates from $0$ through $n - 1$, so \texttt{x 0}
is the first coordinate of a point \texttt{x}.

\leanquote{Plane, Space}

We lift a planar point $x$ to height $h$ via Mathlib's \texttt{!$_2$[x, y, z]}, which
constructs the vector $(x, y, z)$ with the subscript $2$ specifying the Euclidean
$\ell_2$ metric.

\leanquote{lift}

A \defn{prismatoid} $\boldsymbol{\mathcal{P}}$ is the convex hull of two convex polygons
in parallel planes at heights $0$ and $h$.
The finite planar point sets \texttt{b} and \texttt{a} generate the polygons and may
include points that are not vertices; either polygon may degenerate to a segment or a point.
Our theorems require a solid body (nonempty interior in 3D space), so $h$ is
nonzero; a negative $h$ places the lid below the base.
Throughout the formalization, we write \texttt{$\boldsymbol{\mathcal{P}}$ : Prismatoid}
for the data \texttt{$\boldsymbol{\mathcal{P}}$.b}, \texttt{$\boldsymbol{\mathcal{P}}$.a},
and \texttt{$\boldsymbol{\mathcal{P}}$.h}, and \texttt{P : Set Space} for a polyhedron
such as \texttt{$\boldsymbol{\mathcal{P}}$.body}.

\leanquote{Prismatoid}

The \defn{base} $\boldsymbol{\mathcal{P}}\texttt{.B}$ is the polygon spanned by the finite
planar point set $\boldsymbol{\mathcal{P}}\texttt{.b}$ and lifted to height $0$;
similarly, the \defn{lid} $\boldsymbol{\mathcal{P}}\texttt{.A}$ is spanned by
$\boldsymbol{\mathcal{P}}\texttt{.a}$ at height $\boldsymbol{\mathcal{P}}\texttt{.h}$.
The \defn{body} $\boldsymbol{\mathcal{P}}\texttt{.body}$ is the convex hull of their union.
A prismatoid is \defn{solid} when its convex body has nonempty interior in 3D space.
Here \texttt{convexHull $\R$} takes the convex hull over the reals,
\texttt{S.image f} is the image of set $S$ under function $f$,
and \texttt{S.Nonempty} means that set $S$ contains a point.

\leanquote{Prismatoid.B, Prismatoid.A, Prismatoid.body, Prismatoid.IsSolid}

More generally, a \defn{solid convex polytope} is the convex hull of a finite point set
with nonempty interior in space.
A $d$-dimensional \defn{face} $S$ of a convex polyhedron $P$ is an exposed set of affine
dimension $d$; vertices, edges, and facets have dimensions $0$, $1$, and $2$, respectively.
For nonempty $S$, \texttt{IsExposed $\R$ P S} means that $S$ consists of all points of $P$
maximizing some linear functional, and \texttt{(affineSpan $\R$ S).finDim} is the dimension
of the smallest affine subspace containing $S$.
Finally, \texttt{Facet P} is the subtype of 2-dimensional faces of $P$, pairing each
point set $S$ with a proof that it is a facet.

\leanquote{IsSolidPolytope, IsFace, Facet}

We also register a \texttt{SetLike (Facet P) Space} instance, telling Lean to treat a
facet \texttt{F : Facet P} like its underlying set of points: \texttt{x $\in$ F} tests
membership, \texttt{x : F} binds a point together with a proof of membership, and
\texttt{(x : Space)} recovers its spatial point.

\leanquote{instance.SetLike}

\subsection{Edge Unfolding}

An \defn{edge unfolding} of a solid convex polytope $P$ places one rigid copy of each
facet of $P$ in the plane without overlap, forming an interior-connected polygonal region.
In Lean, \texttt{EdgeUnfolding P} is a structure bundling the planar placement data
(\texttt{develop}) with four proof fields certifying required properties:
\begin{itemize}
\item \texttt{polytope} proves that $P$ is a solid convex polytope;
\item \texttt{develop F} gives the planar development of each facet $F$;
\item \texttt{rigid} proves that each \texttt{develop F} preserves distances (is an isometry);
\item \texttt{nonoverlap} proves that two planar points coincide only if they come from
  the same point on $P$ (ruling out overlapping interiors and unintended boundary contacts,
  while allowing a point on a cut to have several planar copies); and
\item \texttt{connected} proves that the net (the union of the developed facets) has
  nonempty, path-connected interior.
  Here \texttt{Set.range f} is the set of all values of function $f$, and
  \texttt{$\bigcup$ F} takes the union over all facets $F$.
\end{itemize}

\leanquote[fielddoc=false]{EdgeUnfolding}

\noindent
\textbf{Theorem~1 (Edge unfolding).}
Every solid prismatoid has an edge unfolding, even when the base, the lid, or both
degenerate to points or segments.
Here \texttt{\_} stands for an unnamed unfolding, and \texttt{True} supplies the trivial
condition required by \texttt{$\exists$}.
The ellipsis ``\texttt{...}'' represents the proof (from
\href{https://github.com/edemaine/prismatoid-unfolding/blob/main/lean/AbstractBridge.lean}{\texttt{AbstractBridge}}),
omitted here and in the remaining theorems to focus on the statements.

\leanquote{prismatoids_edge_unfold}

\subsection{(Monotone) Blooming}

In the definitions that follow,
\href{https://github.com/edemaine/prismatoid-unfolding/blob/main/lean/Abstract.lean}{\texttt{Abstract.lean}}
declares an implicit polyhedron
parameter $P$ so later definitions can omit the parameter \texttt{(P : Set Space)} and
Lean infers which polyhedron $P$ is from arguments such as \texttt{U : EdgeUnfolding P}
or \texttt{F : Facet P}.

\leanquote{variable.P}

The \defn{hinge graph} \texttt{U.hinges} of an edge unfolding $U$ is a subgraph of the
dual graph of $P$: two distinct facets $F$ and $G$ are \defn{hinged} (\texttt{U.hinges.Adj F G})
exactly when their planar copies share at least two distinct points.
(\texttt{S.Nontrivial} means that set $S$ contains at least two distinct points, as
along a shared edge.)
Here \texttt{SimpleGraph.fromRel} symmetrizes the relation and excludes loops.
(Hinge graphs are necessarily trees, though we do not need that fact in the specification.)

\leanquote{EdgeUnfolding.hinges}

A \defn{blooming} moves each closed facet continuously and rigidly from the solid to the
flat net.
During unfolding, contacts may disappear, but no new contacts may form; this forbids
proper crossings throughout the motion while allowing the two copies of a cut edge to
separate and keeping hinges joined (because their points still coincide in the final net).
In reverse, the motion behaves like ``sticky paper'', because points that touch during
folding must stay together.
In a \defn{monotone blooming}, distances across each hinge never decrease, so neither
does its interior dihedral angle.

In Lean, \texttt{Path a b} is a continuous map on $[0, 1]$ with prescribed endpoints $a$
and $b$.
For each facet $F$, \texttt{f F} is a path of maps from $F$ to space whose initial map
\texttt{($\uparrow$)} is the inclusion of $F$ into space (forgetting the proof of
membership in $F$) and whose final map is \texttt{lift 0 $\circ$ U.develop F},
where $\circ$ denotes function composition.
Thus, as time $t$ goes from $0$ to $1$, \texttt{f F t x} moves a point \texttt{x : F}
continuously from $x$ to \texttt{lift 0 (U.develop F x)},
with \texttt{Isometry (f F t)} keeping distances within $F$ constant.
\texttt{Monotone} means nondecreasing, here applied to pairwise distances between hinged
facets over time.
\texttt{Antitone} means nonincreasing; for the contact condition, this means that
contact at any time implies contact at all earlier times.

\leanquote{EdgeUnfolding.IsMonotoneBlooming, EdgeUnfolding.BloomsMonotonically}

\noindent
\textbf{Theorem~2 (Monotone blooming).}
Every solid prismatoid admits an edge unfolding that blooms monotonically.

\leanquote{prismatoids_bloom}

\subsection{Petal Blooming}

A \defn{petal unfolding} keeps every base edge and exactly one lid edge, with the bridge
from base to lid consisting of either one trapezoid ($F = G$) or two hinged triangles $F$
and $G$ (where $F$ meets the lid at a single vertex and $G$ meets the base at a single
vertex).
In \texttt{IsPetal}, \texttt{$\uparrow$F} denotes the underlying point set
\texttt{(F : Set Space)} of facet $F$, so \texttt{$\uparrow$b = $\boldsymbol{\mathcal{P}}$.B} and
\texttt{$\uparrow$a = $\boldsymbol{\mathcal{P}}$.A} identify $b$ and $a$ as the base and
lid facets.
Two distinct facets share an edge exactly when their intersection $S$ contains at least
two distinct points (\texttt{S.Nontrivial}).
Here $H$ ranges over all facets of $\boldsymbol{\mathcal{P}}\texttt{.body}$, while $F$ and
$G$ are the bridge facets.
\texttt{$\forall$ H, hinged H a $\leftrightarrow$ H = G}
says only $G$ is hinged to the lid.
\texttt{S.Subsingleton} means that set $S$ contains at most one point.
(Every lateral facet meets both the base and the lid.)

\leanquote{IsPetal}

A finite planar point set $b$ \defn{spans a polygon} (\texttt{SpansPolygon b}) if its
convex hull has positive area (nonempty interior), where \texttt{(b : Set Plane)} views
the finite set as a set of points.

\leanquote{SpansPolygon}

\noindent
\textbf{Theorem~3 (Prescribed-base petal blooming).}
If the base and lid of a solid prismatoid $\boldsymbol{\mathcal{P}}$ both have positive
area, then $\boldsymbol{\mathcal{P}}$ admits a petal unfolding with prescribed base
$\boldsymbol{\mathcal{P}}\texttt{.B}$ that blooms monotonically.

\leanquote{prismatoids_petal_bloom}

\subsection{Same Hinges and Blooming Schedule at All Heights}

A \defn{blooming schedule} $\tau$ assigns each hinge a nonempty open time interval in
$[0, 1]$, pairwise disjoint so that hinges open one at a time.
An unfolding $U$ \defn{blooms monotonically on schedule $\tau$} (\texttt{U.BloomsOn $\tau$})
if it admits a monotone blooming in which each hinge is partway open only during its
assigned interval.
We test this by asking when the distance $d(t)$ between points on the two hinged facets
lies strictly between its initial value $d(0)$ and final value $d(1)$.

In Lean, \texttt{Sym2 (Facet P)} is the type of unordered pairs \texttt{s(F, G)} of
facets, and \texttt{U.hinges.edgeSet} consists of the pairs joined by a hinge.
As a type, \texttt{unitInterval} consists of real numbers $t$ with a proof that
$0 \le t \le 1$, so \texttt{$\tau$ e : Set unitInterval} is a subset of $[0, 1]$.
\texttt{E.PairwiseDisjoint $\tau$} means that, for any two distinct edges $e$ and $e'$
in edge set $E$, $\tau(e)$ and $\tau(e')$ have no time in common.
\texttt{Set.Ioo a b} is the open interval $(a, b)$, so consecutive intervals may share an
endpoint.

\leanquote{EdgeUnfolding.BloomsOn}

An edge unfolding $U$ of a prismatoid $\boldsymbol{\mathcal{P}}$ \defn{works at all heights} (\texttt{WorksAtAllHeights $\boldsymbol{\mathcal{P}}$ U})
if $\boldsymbol{\mathcal{P}}$ can bloom with the same hinges and the same schedule $\tau$ at every
nonzero height $h$.
(Angles and speeds within each interval may depend on $h$.)
Here \texttt{\{ $\boldsymbol{\mathcal{P}}$ with h := h \}} copies $\boldsymbol{\mathcal{P}}$
with only its height changed.
A graph isomorphism \texttt{e : U.hinges $\simeq$g U'.hinges} is a bijection of facets
that preserves hinge adjacency in both directions.
The underlying point set \texttt{$\uparrow$(e F)} of the facet \texttt{e F} must equal
the image of $F$ under vertical scaling by $h / \boldsymbol{\mathcal{P}}\texttt{.h}$,
which fixes the base and takes the lid from height $\boldsymbol{\mathcal{P}}\texttt{.h}$
to height $h$.
Finally, \texttt{e.symm} is the inverse bijection, so \texttt{Sym2.map e.symm} maps both
facets of a hinge back to their original facets and \texttt{$\tau$ $\circ$ Sym2.map e.symm}
gives it the same time interval.

\leanquote{WorksAtAllHeights}

\noindent
\textbf{Theorem~4 (Height-independent hinges and schedule).}
Every solid prismatoid can bloom with the same hinges and schedule at every nonzero
height, even when the base, the lid, or both degenerate to points or segments.

\leanquote{prismatoids_same_hinges_at_all_heights}

\subsection{Caterpillar Cuts at All Heights}

The \defn{cuts} of an unfolding $U$ (\texttt{U.cuts}) are the edges $e$ of $P$
(\texttt{IsFace P e 1}) whose two incident facets are not hinged together.

\leanquote{EdgeUnfolding.cuts}

In a \defn{caterpillar} unfolding $U$ (\texttt{IsCaterpillar $\boldsymbol{\mathcal{P}}$ U})
of a prismatoid $\boldsymbol{\mathcal{P}}$, the cuts consist of a simple path (\defn{spine})
through all lid vertices, together with one leaf edge joining each base vertex $b$ to a lid
vertex \texttt{tip b}.
Here \texttt{S.extremePoints $\R$} is the vertex set of a convex polygon $S$.
Each edge \texttt{e $\in$ U.cuts} is a set of points, the closed segment
\texttt{segment $\R$ p q} between its endpoints $p$ and $q$.
The bijection \texttt{spine : Fin n $\simeq$ lidVertices} numbers the $n$ lid vertices
from $0$ to $n - 1$, and \texttt{SimpleGraph.pathGraph n} joins consecutive indices.
The set-builder notation \texttt{\{edge b (tip b) | b : baseVertices\}} collects the leaf
edges, one for each base vertex $b$.

\leanquote{IsCaterpillar}

\noindent
\textbf{Theorem~5 (Prescribed-base caterpillar petal blooming at all heights).}
If the base and lid of a solid prismatoid $\boldsymbol{\mathcal{P}}$ both have positive
area, then $\boldsymbol{\mathcal{P}}$ admits a petal unfolding with prescribed base
$\boldsymbol{\mathcal{P}}\texttt{.B}$ whose cuts form a caterpillar and whose hinges and
blooming schedule work at every nonzero height.

\leanquote{prismatoids_same_caterpillar_cuts_at_all_heights}

\section{Hybrid Human/AI Paper}
\seclab{AI}

We made heavy use of AI to find, write, and formalize the proof,
and we do not claim that this paper is a complete human-readable account of it.
Instead, this paper
(\href{https://github.com/edemaine/prismatoid-unfolding/blob/main/paper.tex}{\texttt{paper.tex}})
is the \emph{human half} of a hybrid human/AI paper, containing only the part intended for humans:
an explanation of the problem and its history (Section~\secref{Intro}),
the main intuition behind the edge-unfolding algorithm and blooming motion
(Sections~\secref{Algorithms}--\secref{Blooming}),
and the precise formalization of the theorem statements (Section~\secref{Lean}).
The rigor of the proof comes from the Lean~4 formalization rather than from the text.

The \href{https://edemaine.github.io/prismatoid-unfolding/slop.pdf}{companion \emph{AI half}} is a much longer LLM-generated technical overview
(\href{https://edemaine.github.io/prismatoid-unfolding/slop.pdf}{\texttt{slop.pdf}}),
not meant for human consumption,
which gives the full details of the construction and proofs.
It also gives a linear-time algorithm analysis, and a correction to a bug in~\cite{bdm}.
Both halves are available in
\href{https://github.com/edemaine/prismatoid-unfolding}{the repository}~\cite{ErikPrismatoidRepo},
together with the complete Lean code
(\href{https://github.com/edemaine/prismatoid-unfolding/tree/main/lean}{\texttt{lean/}}),
exact-arithmetic Python verification tools
(\href{https://github.com/edemaine/prismatoid-unfolding/tree/main/python}{\texttt{python/}}),
Mathematica examples
(\href{https://github.com/edemaine/prismatoid-unfolding/tree/main/mathematica}{\texttt{mathematica/}}),
and an \href{https://edemaine.github.io/prismatoid-unfolding/}{interactive visualizer}
(\href{https://github.com/edemaine/prismatoid-unfolding/tree/main/web}{\texttt{web/}}).

\section*{Acknowledgments}

We thank the MIT CompGeom Group for helpful discussions
and for providing an inspiring atmosphere.
We used the following LLM models:
GPT 6.2 Astra, GPT 6.3 Astra, and Gemini 4 Neon.
\leanquotetrademark

\AddToHook{cmd/thebibliography/after}{%
  \setlength\itemsep{0pt}%
  \setlength\parskip{0pt}%
}

\bibliographystyle{alpha}
\bibliography{paper}

\newcommand{\etalchar}[1]{$^{#1}$}
\begin{thebibliography}{DDH{\etalchar{+}}11}

\bibitem[ADL{\etalchar{+}}08]{band}
Greg Aloupis, Erik~D. Demaine, Stefan Langerman, Pat Morin, Joseph O'Rourke,
  Ileana Streinu, and Godfried~T. Toussaint.
\newblock Edge-unfolding nested polyhedral bands.
\newblock {\em Computational Geometry: Theory and Applications}, 39(1):30--42,
  2008.

\bibitem[Alo05]{a-rps-05}
Greg Aloupis.
\newblock {\em Reconfigurations of Polygonal Structures}.
\newblock PhD thesis, School of Computer Science, McGill University, 2005.

\bibitem[Bar26]{BarishDurerRepo}
Robert~D. Barish.
\newblock {Durer-Counterexample-Lean4}.
\newblock GitHub repository, November 2026.
\newblock \url{https://github.com/RBarish-UTokyo/Durer-Counterexample-Lean4}.

\bibitem[BDE{\etalchar{+}}03]{bdekms-upcf-03}
Marshall Bern, Erik~D. Demaine, David Eppstein, Eric Kuo, Andrea Mantler, and
  Jack Snoeyink.
\newblock Ununfoldable polyhedra with convex faces.
\newblock {\em Computational Geometry: Theory and Applications}, 24(2):51--62,
  2003.

\bibitem[BDM21]{bdm}
Vincent Bian, Erik~D. Demaine, and Rachana Madhukara.
\newblock Edge-unfolding prismatoids: Tall or rectangular base.
\newblock In {\em Proceedings of the 33rd Canadian Conference on Computational
  Geometry ({CCCG} 2021)}, pages 343--347, 2021.

\bibitem[DDH{\etalchar{+}}11]{bloom}
Erik~D. Demaine, Martin~L. Demaine, Vi~Hart, John Iacono, Stefan Langerman, and
  Joseph O'Rourke.
\newblock Continuous blooming of convex polyhedra.
\newblock {\em Graphs and Combinatorics}, 27(3):363--376, 2011.

\bibitem[Dem26]{ErikDurerRepo}
Erik~D. Demaine.
\newblock Ununfoldable convex polyhedra: {M}ore counterexamples to
  {D}{\"u}rer's conjecture.
\newblock GitHub repository, December 2026.
\newblock \url{https://edemaine.github.io/ununfoldable-convex/}.

\bibitem[DiB90]{DiBiase90}
Julie DiBiase.
\newblock {\em Polytope Unfolding}.
\newblock Undergraduate thesis, Smith College, 1990.

\bibitem[DO07]{do07}
Erik~D. Demaine and Joseph O'Rourke.
\newblock {\em Geometric Folding Algorithms: Linkages, Origami, Polyhedra}.
\newblock Cambridge University Press, 2007.

\bibitem[DO26]{ErikPrismatoidRepo}
Erik~D. Demaine and Joseph O'Rourke.
\newblock Edge unfolding and continuous blooming of convex prismatoids.
\newblock GitHub repository, December 2026.
\newblock \url{https://github.com/edemaine/prismatoid-unfolding}.

\bibitem[D{\"u}r25]{durer}
Albrecht D{\"u}rer.
\newblock {\em Underweysung der Messung, mit dem Zirckel und Richtscheyt}.
\newblock Hieronymus Andreae, Nuremberg, 1525.

\bibitem[Gho14]{ghomi14}
Mohammad Ghomi.
\newblock Affine unfoldings of convex polyhedra.
\newblock {\em Geometry \& Topology}, 18(5):3055--3090, 2014.

\bibitem[HT88]{ht-cws-88}
Michael~E. Houle and Godfried~T. Toussaint.
\newblock Computing the width of a set.
\newblock {\em {IEEE} Transactions on Pattern Analysis and Machine
  Intelligence}, 10(5):761--765, 1988.

\bibitem[Lan26]{LangermanEdgeUnfoldings}
Stefan Langerman.
\newblock Edge unfoldings of small convex polytopes ({D}{\"u}rer's problem, $n
  \le 6$).
\newblock GitHub repository, November 2026.
\newblock \url{https://github.com/slef/EdgeUnfoldings}.

\bibitem[MP08]{mp08}
Ezra Miller and Igor Pak.
\newblock Metric combinatorics of convex polyhedra: Cut loci and nonoverlapping
  unfoldings.
\newblock {\em Discrete \& Computational Geometry}, 39(1--3):339--388, 2008.

\bibitem[O'R01]{o-upwo-01}
Joseph O'Rourke.
\newblock Unfolding prismoids without overlap.
\newblock Unpublished manuscript, 2001.

\bibitem[O'R07]{orourke-band}
Joseph O'Rourke.
\newblock Band unfoldings and prismatoids: A counterexample.
\newblock Technical Report 087, Smith College; arXiv:0710.0811, October 2007.
\newblock \url{https://arxiv.org/abs/0710.0811}.

\bibitem[O'R13]{o-ufncp-13}
Joseph O'Rourke.
\newblock Unfolding face-neighborhood convex patches: Counterexamples and
  positive results.
\newblock In {\em Proceedings of the 25th Canadian Conference on Computational
  Geometry ({CCCG} 2013)}, pages 79--84, August 2013.
\newblock Full version includes 6-page appendix; precursor arXiv:1205.2048,
  \url{https://arxiv.org/abs/1205.2048}.

\bibitem[O'R17]{o-eunfcc-add-17}
Joseph O'Rourke.
\newblock Addendum to: {E}dge-unfolding nearly flat convex caps.
\newblock arXiv:1709.02433, September 2017.
\newblock \url{https://arxiv.org/abs/1709.02433}.

\bibitem[O'R18]{o-eunfcc-18}
Joseph O'Rourke.
\newblock Edge-unfolding nearly flat convex caps.
\newblock In {\em Proceedings of the 34th International Symposium on
  Computational Geometry ({SoCG} 2018)}, volume~99 of {\em Leibniz
  International Proceedings in Informatics (LIPIcs)}, pages 64:1--64:14, 2018.

\bibitem[OV24a]{SkCL-CCCG}
Joseph O'Rourke and Costin V{\^\i}lcu.
\newblock Skeletal cut loci on convex polyhedra.
\newblock In {\em Proceedings of the 36th Canadian Conference on Computational
  Geometry ({CCCG} 2024)}, pages 25--31, July 2024.

\bibitem[OV24b]{ov-sklcp-2024}
Joseph O'Rourke and Costin V{\^\i}lcu.
\newblock Skeletal cut loci on convex polyhedra.
\newblock arXiv:2312.01534v3, February 2024.
\newblock \url{https://arxiv.org/abs/2312.01534}.

\bibitem[Rad22]{radons2022discrete}
Manuel Radons.
\newblock {\em Discrete Geometry and Optimization}.
\newblock PhD thesis, Technische Universit{\"a}t Berlin, 2022.

\bibitem[Rad24]{radons}
Manuel Radons.
\newblock Edge-unfolding nested prismatoids.
\newblock {\em Computational Geometry: Theory and Applications}, 116:102033,
  2024.

\bibitem[She75]{shephard}
Geoffrey~C. Shephard.
\newblock Convex polytopes with convex nets.
\newblock {\em Mathematical Proceedings of the Cambridge Philosophical
  Society}, 78(3):389--403, 1975.

\bibitem[SK26]{ShiotaKamataDurerRepo}
Takumi Shiota and Tonan Kamata.
\newblock Convex ununfoldable polyhedra.
\newblock GitHub repository, December 2026.
\newblock \url{https://github.com/ShiotaTakumi/ConvexUnunfoldablePolyhedra}.

\end{thebibliography}

\end{document}